\documentclass[aps,prl,reprint,floatfix,amsmath,amssymb,nofootinbib,superscriptaddress]{revtex4-2}
\usepackage{graphicx}
\newcommand{\hc}{\hbar c}
\newcommand{\tr}{\operatorname{tr}}
\newcommand{\avg}[1]{\left\langle #1\right\rangle}
\newcommand{\lead}[1]{\par\textit{#1.}---}
\begin{document}
\title{Testing the Coherence Energy Hypothesis with Hadron Masses}
\author{Zhicheng He}
\email{zcho@ustc.edu.cn}
\affiliation{Department of Astronomy, University of Science and Technology of China, Hefei, Anhui 230026, China}
\affiliation{School of Astronomy and Space Science, University of Science and Technology of China, Hefei 230026, China}

\author{Shusheng Xu}
\email{xuss@njupt.edu.cn}
\affiliation{School of Science, Nanjing University of Posts and Telecommunications, Nanjing 210023, China}

\begin{abstract}
Can the rest mass of a hadron be inferred from its internal spatial correlations and spin? We test a coherence energy model in which the rest energy is proportional to a collective spin factor and inversely proportional to an internal coherence length. On three $24^3$ lattice QCD ensembles, centered charge-density profiles for $\rho$, $N$, and $\Delta$ yield a root-mean-square logarithmic error of $0.061$ dex. The same spatial prescription fails for the pion. With a chiral relation calibrated on two external pion masses, we recover the mass ordering with a root-mean-square logarithmic error of $0.05$ dex across twelve energies. These results suggest that internal quantum coherence may provide a common physical origin for hadron masses. The agreement with lattice QCD provides independent support for the physical reality of coherence energy and its potential universality across microscopic and cosmological scales.
\end{abstract}
\maketitle
\setlength{\abovedisplayskip}{5pt plus 2pt minus 2pt}
\setlength{\belowdisplayskip}{5pt plus 2pt minus 2pt}
\setlength{\textfloatsep}{11pt plus 2pt minus 2pt}
\setlength{\dbltextfloatsep}{11pt plus 2pt minus 2pt}

\lead{Introduction}
Can spatial correlations carry enough energy to account for phenomena attributed to dark matter and dark energy? A proposed extension of general relativity retains the Einstein tensor and adds a nonlocal term to the stress-energy tensor. This term weights the contribution of two fluctuating field elements by the square of their normalized correlation \cite{heTensor}. Long-range magnetic correlations have been used to model the Milky Way rotation curve \cite{heMW}. On cosmological scales, correlated scalar fluctuations have been proposed to drive accelerated expansion, with an energy density proportional to the fluctuation variance times the coherence volume \cite{heDE}.

Imagine an observer inside a proton who can identify its three valence quarks and measure the proton's rest energy, yet cannot resolve the dynamics of the quark and gluon fields. At $2$ GeV in the $\overline{\rm MS}$ scheme, the observer would infer $(2m_u+m_d)c^2\simeq 9$ MeV from the quark current masses, compared with $m_pc^2\simeq 938$ MeV \cite{pdg}. Would the observer invoke dark matter to explain the apparent $99\%$ shortfall? This comparison depends on the scale and scheme of the quark masses. QCD accounts for the proton mass through quark and gluon dynamics \cite{durr,ji,ji2,yang}. An observer studying a galaxy counts that entire mass as baryonic matter.

We propose that coherence energy may be a universal source of mass at successive levels of structure. For a composite at level $\ell$, we write
\begin{equation*}
 M^{(\ell)}=\sum_i M_i^{(\ell-1)}
 +\frac{E_{\rm conv}^{(\ell)}+E_{\rm coh}^{(\ell)}}{c^2}.
\end{equation*}
Each constituent mass already includes its internal coherence energy. At the new level, $E_{\rm coh}^{(\ell)}$ accounts for correlations between constituents. The signed term $E_{\rm conv}^{(\ell)}$ includes the remaining kinetic and interaction energies. Each contribution must be assigned once. See Supplemental Material~\cite{massSM}. Table~\ref{tab:scales} compares three possible manifestations of coherence energy.

\begin{table*}[t]
\caption{Proposed manifestations of coherence energy across three scales. The lengths are illustrative. On cosmological scales the hypothesis concerns an energy density and pressure.}
\label{tab:scales}
\begin{ruledtabular}
\renewcommand{\arraystretch}{1.13}
\begin{tabular*}{\textwidth}{@{\extracolsep{\fill}}llll@{}}
 & \textbf{Proton} & \textbf{Galaxy} & \textbf{Universe}\\
\hline
Degrees of freedom & Quarks and gluons & Baryons and magnetic fields & An ultralight scalar field\\
Carrier of coherence & QCD field fluctuations & Magnetic field fluctuations & Scalar field fluctuations\\
Coherence scale & fm & kpc & Gpc\\
Phenomenon & Proton rest mass & Apparent dark matter & Dark energy\\
\hline
Proposed common origin & \multicolumn{3}{c}{Coherence energy associated with spatial correlations of field fluctuations}\\
\end{tabular*}
\end{ruledtabular}
\end{table*}

Agreement with gravitational observations alone cannot establish that these correlations carry physical energy. The proposal still requires a microscopic derivation and independent tests. Hadron masses offer a stringent test of the proposed universality of coherence energy because lattice QCD provides two distinct observables, the internal spatial distribution of charge and the energy spectrum. We ask whether one can estimate the latter from the former and the spin structure of the state.

A squared correlation integral links the microscopic and gravitational models. The inverse dependence of rest energy on coherence length is an additional microscopic hypothesis. Its success would support a common role for coherence across scales, while the gravitational coupling of that energy would still require separate evidence.

The pion and the $\rho$ share light valence flavors but respond differently to changes in quark mass. The nucleon and the $\Delta$ offer a parallel test with three quarks. Lattice QCD computes their spectra from quark and gluon dynamics \cite{durr,aoki,bors}.

The energy-momentum tensor resolves quark and gluon contributions to rest energy \cite{ji,ji2,yang}. Its form factors probe energy and stress distributions \cite{shan,hack}. Equal-time two-current correlations instead measure the relative positions of constituents \cite{early,profiles,bali,baliN}. They define a length independently of the decay rate used in spectroscopy.

For hadrons we test a stronger hypothesis. Can internal coherence and spin alone predict the full rest energy, including the constituent masses and conventional interactions? The proposed spatial law is
\begin{equation}
E_H^{\rm pred}=g_H F_H\frac{\hc}{\xi_H},\quad
 \xi_H^3=\int_{\mathcal V}d^3r\,|f_H(\mathbf r)|^2 .
 \label{eq:law}
\end{equation}
Here $F_H$ is a spin weight and $g_H$ is a dimensionless coupling. We normalize $f_H(0)=1$ and set $g_H=1$ for all spatial predictions. These are separate choices. Fitting $g_H$ to each mass would remove the predictive test. At fixed spin and valence content, doubling $\xi_H$ then halves the predicted mass. Adding Eq.~(\ref{eq:law}) to the QCD mass would double count the rest energy.
\lead{From coherence volume to inverse length}
For a homogeneous field with variance $C_0$ and normalized correlation $f$, a spatially constant pair amplitude gives $\rho_{\rm pair}=(\lambda C_0/2)\int d^3r\,|f|^2=\lambda C_0\xi^3/2$ \cite{heDE}. What changes if the amplitude itself varies with separation? In a four-dimensional conformal vacuum, the connected energy-density correlator scales as the inverse eighth power of Euclidean distance \cite{osborn}. Integrating over relative time gives a candidate static kernel proportional to $\hc/r^7$ at nonzero separation. Two spatial integrations then supply six powers of length. For a single-scale state this leaves $\hc/\xi$ if renormalization preserves scaling (End Matter). This argument motivates the exponent in Eq.~(\ref{eq:law}). It fixes neither the overall normalization nor $F_H$.

\lead{Collective spin amplitude}
Work in the hadron rest frame with $n$ valence quarks and antiquarks of spin $1/2$.We use the ground-state quark-model assignment \(L=0\), so the hadron total angular momentum \(J\) equals the total constituent spin \(S\). In this sector we write \(J\) for the common value~\cite{pdg}. Both quark and antiquark spin spaces carry the spin-$1/2$ representation of rotations. Spin operators in the derivation are dimensionless. For $a,b\in\{\uparrow,\downarrow\}$ define matrix units $Q_i^{ab}=|a\rangle_i\langle b|$ acting trivially on the other spins. Their collective sum is
\begin{equation}
 Q=\sum_{i=1}^{n}Q_i=
 \begin{pmatrix}
 n/2+S_z & S_+\\
 S_- & n/2-S_z
 \end{pmatrix},
 \qquad \mathbf S=\sum_i\mathbf s_i .
 \label{eq:Q}
\end{equation}
A unitary change of spin basis preserves the summed squared transition norm. Its indices label physical spin transitions without auxiliary particles.
For a normalized hadron spin state $|H\rangle$, the transition amplitude to a final spin state $|f\rangle$ is
\begin{equation}
 {\cal A}^{ab}_{fH}=\sum_i\langle f|Q_i^{ab}|H\rangle .
\end{equation}
For a normalized hadron spin state \(|H\rangle\), define the collective transition matrix element
\begin{equation}
 {\cal A}^{ab}_{fH}=\langle f|Q^{ab}|H\rangle
 =\sum_i\langle f|Q_i^{ab}|H\rangle .
\end{equation}
No assumption of equal amplitudes or a common phase is made. Summing \(|{\cal A}^{ab}_{fH}|^2\) over a complete set of final spin states gives, by completeness,
\(\sum_f |{\cal A}^{ab}_{fH}|^2=\langle H|(Q^{ab})^\dagger Q^{ab}|H\rangle\).
We then define the collective spin weight by
\begin{equation}
 F_H=\frac12\avg{\tr(Q^\dagger Q)}_H
 =\frac12\sum_{a,b}\avg{(Q^{ab})^\dagger Q^{ab}}_H .
 \label{eq:norm}
\end{equation}
The trace sums transitions and the expectation acts on the physical state; averaging first would discard transition strengths. The factor \(1/2\) sets \(F=1\) for one spin. Equation~(\ref{eq:norm}) is a definition of the collective spin weight, not a QCD-derived identity. It is motivated by rotational invariance and normalization: it is the quadratic invariant obtained by summing transition strengths over final spin states. The physical hypothesis tested below is that this invariant enters the coherence-energy coupling with a common coefficient; this is not implied by the spin algebra alone.
Using \(S_+S_-+S_-S_+=2(\mathbf S^2-S_z^2)\) in Eq.~(\ref{eq:norm}) gives the operator identity
\begin{equation}
 \frac12\tr(Q^\dagger Q)=\frac{n^2}{4}I+\mathbf S^2,
 \qquad
 F_H=\frac{n^2}{4}+\langle \mathbf S^2\rangle_H
 =\frac{n^2}{4}+S(S+1) .
 \label{eq:F}
\end{equation}
Here \(\mathbf S=\sum_i\mathbf s_i\) is the total constituent-spin operator, not the orbital angular momentum. In the \(L=0\) sector, \(S=J\), so Eq.~(\ref{eq:F}) can equivalently be written \(F_H=n^2/4+J(J+1)\).
Every polarization has the same weight. Substituting this result into Eq.~(\ref{eq:law}) gives the predicted hadron mass,
\begin{equation}
 M_Hc^2=g_H\left[\frac{n^2}{4}+S(S+1)\right]\frac{\hc}{\xi_H},
 \qquad S=J\ \ (L=0).
 \tag{5a}\label{eq:hadronmass}
\end{equation}
The spin algebra determines the bracketed factor. Its use as an energy weight and the choice $g_H=1$ are physical assumptions. At equal length and coupling the triplet-to-singlet energy ratio is three.
\lead{Exchange interference}
The same identity separates the self and exchange terms. Multiplication of the matrix units gives
\begin{equation}
 \sum_{a,b}(Q_i^{ab})^\dagger Q_j^{ab}=
 \begin{cases}
 2I,&i=j,\\
 P_{ij},&i\ne j,
 \end{cases}
\end{equation}
where $P_{ij}=I/2+2\mathbf s_i\cdot\mathbf s_j$ exchanges the two spin labels only. The two ordered terms for each distinct pair combine to give
\begin{equation}
 F_H=n+\sum_{i<j}\avg{P_{ij}}_H .
 \label{eq:swap}
\end{equation}
The factor $1/2$ converts ordered pairs into unordered pairs. All $n$ self terms survive in the spin norm. They do not add spatial self-interactions to the energy kernel. Spin antisymmetry gives $2-1=1$ for a singlet, while symmetry gives $2+1=3$ for a triplet. Squaring each exchange separately would lose the sign. Both like- and unlike-flavor pairs contribute.
For three spins, the mixed symmetry of the nucleon can be seen directly in the state
\begin{equation}
 |\chi\rangle=\frac{2|\uparrow\uparrow\downarrow\rangle
 -|\uparrow\downarrow\uparrow\rangle
 -|\downarrow\uparrow\uparrow\rangle}{\sqrt{6}} .
\end{equation}
Here $\langle P_{12}\rangle=1$ and $\langle P_{13}\rangle=\langle P_{23}\rangle=-1/2$. The individual exchanges cancel in the sum. In a fully symmetric spin state all three exchanges give $+1$. Equation~(\ref{eq:F}) guarantees the same total for any state within the corresponding spin sector.

\lead{Permutation symmetry}
For $n$ spin doublets, Schur--Weyl duality associates total spin $J$ with a two-row Young diagram of lengths $\lambda_1=n/2+J$ and $\lambda_2=n/2-J$ \cite{fulton}. Substitution gives
\begin{equation}
 F_H=\frac{\lambda_1(\lambda_1+1)}{2}
     +\frac{\lambda_2(\lambda_2-1)}{2}.
 \label{eq:young}
\end{equation}
For $n=2,3$ the second row has at most one box. Consequently, the effective count defined by $F_H=N_{\rm eff}(N_{\rm eff}+1)/2$ equals $\lambda_1$ in these sectors. The values for $\pi,\rho,N,\Delta$ are $1,2,2,3$, respectively. This equality describes an energy weight and does not establish a count of independently fluctuating modes. For $n=4$, $J=0$, Eq.~(\ref{eq:young}) gives four, whereas counting the first row alone gives three.

\begin{table}[t]
\caption{Spin weights from coherent addition before squaring. The Young diagram is specified by its row lengths. The final column displays the self and exchange contributions separately.}
\label{tab:spin}
\begin{ruledtabular}
\begin{tabular}{cccccc}
$H$ & $n$ & $J$ & $(\lambda_1,\lambda_2)$ & $N_{\rm eff}$ & $F_H$\\
\hline
$\pi$ & 2 & 0 & $(1,1)$ & 1 & $2-1=1$\\
$\rho$ & 2 & 1 & $(2,0)$ & 2 & $2+1=3$\\
$N$ & 3 & $1/2$ & $(2,1)$ & 2 & $3+0=3$\\
$\Delta$ & 3 & $3/2$ & $(3,0)$ & 3 & $3+3=6$\\
\end{tabular}
\end{ruledtabular}
\end{table}
Table~\ref{tab:spin} thus gives a single prescription for the four channels,
\begin{equation}
 (F_\pi,F_\rho,F_N,F_\Delta)=(1,3,3,6).
\end{equation}
With common $g_H$, the weights constrain products of spatially predicted energies and lengths. For example, $E_\rho/E_\pi=3\xi_\pi/\xi_\rho$ and $E_\Delta/E_N=2\xi_N/\xi_\Delta$. A direct mass ratio of three or two would require equal spatial lengths within the pair.

Rotations allow separate weights for the trace and traceless parts of $Q$. Equation~(\ref{eq:norm}) fixes their relative normalization. Coupling the resulting invariant to spatial coherence is the physical hypothesis.
\begin{figure*}[t]
\includegraphics[width=0.93\textwidth]{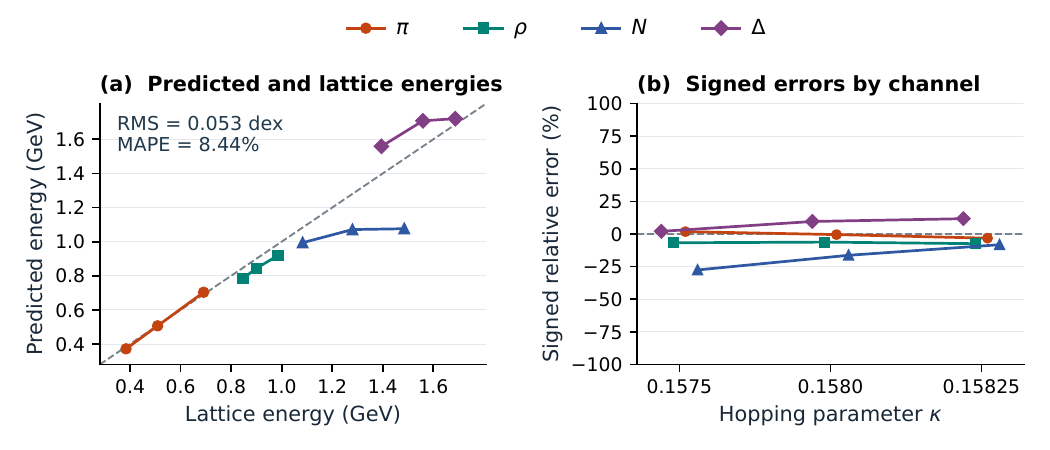}
\caption{(a) Predicted energies versus lattice spectroscopy for $\pi$, $\rho$, $N$, and $\Delta$. The pion estimates use the chiral relation calibrated on two external masses (Fig.~\ref{chiplot}). The other channels use centered periodic profiles at $L=24a$. Lines connect each channel across ensembles. The dashed diagonal marks equality. RMS and MAPE denote the root-mean-square logarithmic error and mean absolute percentage error across all twelve points. (b) Signed relative errors range from $-27.55\%$ to $+11.74\%$ on a symmetric $\pm100\%$ scale. Small horizontal offsets separate nearby points. Increasing $\kappa$ lowers the simulated pion mass. Published inputs \cite{profiles,delta,chow} lack a joint covariance for correlated error bars.}
\label{fig:test}
\end{figure*}

\lead{Spatial input from lattice QCD}
We reconstruct $f=C_0(\mathbf r)/C_0(0)$ from the single-hadron fits in Eq.~(23) and Table II of Ref.~\cite{profiles}. The two-flavor Wilson calculation measures equal-time $u$ and $d$ charge densities at zero hadron momentum. This proxy need not equal a normalized connected covariance. Applying the unlike-flavor profile to every pair in Eq.~(\ref{eq:swap}) is an approximation.
Let $a$ be the lattice spacing, $x=r/a$, $u=\cos\theta$, and $P_2(u)=(3u^2-1)/2$. In the notation of Ref.~\cite{profiles}, the normalized functions are
\begin{align}
 f_{\pi,N}&=e^{-m_0x^\sigma},\\
 f_{\rho,\Delta}&=\left[e^{-m_0x^\sigma}
 +\frac{A_1}{A_0}x^2 e^{-m_1x^\sigma}P_2(u)\right]^2 .
 \label{eq:profiles}
\end{align}
The parameters $m_0,m_1$ describe shape. The published square for $\rho,\Delta$ precedes the square in Eq.~(\ref{eq:law}). We average normalized longitudinal and transverse $\rho$ profiles with weights $1:2$ before the latter square. Only $|m_z|=3/2$ is available for $\Delta$.
The spherical baseline on each $24^3$ lattice is
\begin{equation}
 X_H^3=(\xi_H/a)^3=2\pi\int_0^{12} x^2 dx\int_{-1}^1 du\,f_H(x,u)^2 .
 \label{eq:int}
\end{equation}
We use Gauss--Legendre quadrature and verify the spherical cases at upper limit $R$ against
\begin{equation}
 X^3=\frac{4\pi\,\gamma(3/\sigma,2m_0R^\sigma)}
 {\sigma(2m_0)^{3/\sigma}},
\end{equation}
where $\gamma$ is the lower incomplete gamma function. Rescaling $\xi_H$ would rescale all predicted energies inversely.

\lead{Which part of a correlation carries coherence?}
A constant density contributes to the squared integral even if it carries no spatial variation. In a periodic cell, subtracting the spatial average of each field before forming a translation-averaged cross correlation removes exactly its zero Fourier mode. This motivates a second length that retains the self term and discards the uniform component.

In lattice coordinates $\mathbf j$, let $\ell=L/a=24$. Following the nearest-image prescription of Ref.~\cite{profiles}, we construct
\begin{align}
 C(\mathbf j)&=\sum_{\mathbf n\in\{-1,0,1\}^3} f_H(\mathbf j+\ell\mathbf n),
 &\bar C&=\ell^{-3}\sum_{\mathbf j}C(\mathbf j),\\
 (\xi_c/a)^3&=\sum_{\mathbf j}\left|\frac{C(\mathbf j)-\bar C}{C(0)-\bar C}\right|^2 .
 \label{center}
\end{align}
We retain the origin and average $\rho$ polarizations before summing images. In the centered calculation we use $\xi_H=\xi_c$ in Eq.~(\ref{eq:hadronmass}). Centering subtracts $\ell^3\bar C^2$ from the sum of squares but also changes the denominator. It has no fitted coefficient and does not guarantee a connected quantum covariance.
\lead{Spectroscopic comparison}
The conversion is $\hc/a=2.56$ GeV \cite{profiles}. We take $E_\pi$, $E_\pi/E_\rho$, and $E_N$ from Table I of Ref.~\cite{profiles} and $E_\Delta$ from the matched Wilson parameters in Table I of Ref.~\cite{delta}. The middle ensemble uses 150 configurations for the profiles and 157 in the spectroscopy reference. For any spatial length $X_H=\xi_H/a$, the scale cancels from $E_H^{\rm pred}/E_H^{\rm lat}=g_H F_H/[X_H(aE_H^{\rm lat}/\hc)]$. These are comparisons at simulated quark masses. We make no extrapolation to physical quark masses.

\begin{table}[t]
\caption{Mass test in GeV at three hopping parameters. $E_Q$ uses the original spherical charge profiles. $E_f$ uses the listed length $\xi_f$ (fm), chiral for $\pi$ and centered for $\rho,N,\Delta$. Signed errors are $\delta_i=100(E_i/E_{\rm lat}-1)$ in percent.}
\label{tab:data}
\setlength{\tabcolsep}{1.2pt}
\begin{ruledtabular}
\begin{tabular}{lccrrrrrr}
$\kappa$ & $H$ & $F$ & $\xi_f$ & $E_{\rm lat}$ & $E_Q$ & $E_f$ & $\delta_Q$ & $\delta_f$\\
\hline
0.1575 & $\pi$ & 1 & 0.281 & 0.691 & 0.5346 & 0.7035 & $-22.63$ & $+1.80$ \\
 & $\rho$ & 3 & 0.644 & 0.986 & 0.7886 & 0.9193 & $-20.00$ & $-6.74$ \\
 & $N$ & 3 & 0.550 & 1.485 & 0.9442 & 1.0759 & $-36.41$ & $-27.55$ \\
 & $\Delta$ & 6 & 0.688 & 1.687 & 1.5191 & 1.7212 & $-9.95$ & $+2.03$ \\
\hline
0.1580 & $\pi$ & 1 & 0.389 & 0.509 & 0.5873 & 0.5067 & $+15.38$ & $-0.46$ \\
 & $\rho$ & 3 & 0.702 & 0.899 & 0.7091 & 0.8435 & $-21.15$ & $-6.21$ \\
 & $N$ & 3 & 0.553 & 1.280 & 0.9223 & 1.0711 & $-27.94$ & $-16.32$ \\
 & $\Delta$ & 6 & 0.693 & 1.559 & 1.4843 & 1.7086 & $-4.79$ & $+9.60$ \\
\hline
0.15825 & $\pi$ & 1 & 0.531 & 0.384 & 0.7244 & 0.3717 & $+88.65$ & $-3.19$ \\
 & $\rho$ & 3 & 0.754 & 0.848 & 0.6893 & 0.7848 & $-18.68$ & $-7.42$ \\
 & $N$ & 3 & 0.595 & 1.083 & 0.8336 & 0.9941 & $-23.03$ & $-8.21$ \\
 & $\Delta$ & 6 & 0.760 & 1.395 & 1.3342 & 1.5588 & $-4.36$ & $+11.74$ \\
\end{tabular}
\end{ruledtabular}
\end{table}

\lead{Results}
Figure~\ref{fig:test} and Table~\ref{tab:data} use Eq.~(\ref{center}) for $\rho,N,\Delta$ and the externally calibrated pion length derived below. For each prescription we denote its estimated energy by $E_k^{\rm pred}$ and weight the twelve targets equally,
\begin{equation}
 D=\left[\frac{1}{12}\sum_{k=1}^{12}
 \log_{10}^2\left(\frac{E_k^{\rm pred}}{E_k^{\rm lat}}\right)\right]^{1/2}.
\end{equation}
\lead{Combined predictions}
We find $D=0.053$ dex, a mean absolute relative error of $8.44\%$, and a median of $7.08\%$. The ordering $E_\pi<E_\rho<E_N<E_\Delta$ holds at every $\kappa$. The respective mean absolute relative errors are $1.82\%$, $6.79\%$, $17.36\%$, and $7.79\%$. The largest error is a $27.55\%$ underestimate of the heaviest nucleon. The nine nonpion points alone give $0.061$ dex and $10.64\%$. The combined score tests two prescriptions because the pion energy uses external chiral inputs.

\lead{Isolating the improvement}
For the original spherical profiles, assigning unit weight everywhere gives $0.593$ dex and $69.1\%$. The spin weights give $0.128$ dex and $24.42\%$ (median $20.57\%$). All nine nonpion energies are low. On the lightest ensemble the predicted pion lies above the $\rho$. Substituting the chiral pion energies gives $0.093$ dex and $14.31\%$. Keeping those energies fixed, the centered periodic prescription reduces the $\rho$ and $N$ errors from $19.94\%$ and $29.13\%$ but increases the $\Delta$ error from $6.37\%$. No overall offset is fitted.

For a direct control, the same periodic cell with all 26 neighboring images but without centering gives $22.10\%$ with chiral pions. Using Eq.~(\ref{center}) for all four channels gives $21.37\%$ without chiral inputs. Hence the combined accuracy depends on the choice of channel observable.

With equal couplings and $F_N=F_\rho$, the measured products $E_N^{\rm lat}\xi_N/(E_\rho^{\rm lat}\xi_\rho)$ should equal unity. Changing from spherical to centered profiles shifts the ratios from $(1.258,1.094,1.056)$ to $(1.287,1.121,1.009)$. The corresponding $\Delta$-to-$\rho$ ratios move from $(1.777,1.656,1.701)$ to $(1.828,1.712,1.657)$, against a prediction of two. Improving the absolute energies does not guarantee better ratios.

\begin{figure}[tb]
\includegraphics[width=0.94\linewidth]{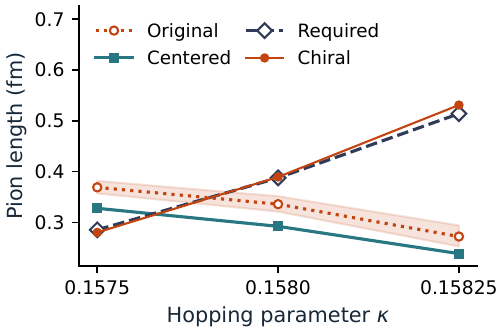}
\caption{Pion lengths from the original charge profile (band from parameter variations in End Matter), centered profile, and calibrated chiral relation. The length required by spectroscopy, $\hc/E_\pi^{\rm lat}$, is a diagnostic only.}
\label{fig:pion}
\end{figure}
\lead{A sign test from the pion}
Figure~\ref{fig:pion} compares the measured profile length with the length required by spectroscopy. Between the heaviest and lightest ensembles, the pion energy falls from 0.691 to 0.384 GeV. The original length also falls, from 0.369 to 0.272 fm. The centered periodic length decreases, from 0.328 to 0.239 fm across the same ensembles. Using the original charge profile in Eq.~(\ref{eq:law}) consequently predicts an increase from 0.535 to 0.724 GeV. For any fixed positive coefficient the ratio of endpoint predictions is 1.36, whereas spectroscopy gives 0.56. This reversal is independent of the spin weight and of the common energy scale.

The lightest pion would require a coherence volume 6.7 times the value obtained from its original charge profile. Varying the integration range or the profile parameters leaves the sign discrepancy intact (End Matter).

\lead{Chiral origin of a long length}
Spontaneous chiral symmetry breaking distinguishes the pion from the other three channels \cite{njl,gold}. The Gell-Mann--Oakes--Renner relation fixes its leading quark-mass dependence \cite{gmor}. To identify the length associated with this symmetry, take $\hbar=c=1$ and expand the two-flavor chiral energy in a small dimensionless rotation $\theta$ of the condensate \cite{wein,gl,flag},
\begin{equation}
 {\cal E}^{(2)}=\tfrac12 F_0^2(\nabla\theta)^2
 +\tfrac12(m_u+m_d)\Sigma\theta^2 .
\end{equation}
Here $F_0$ is the chiral-limit decay constant, distinct from the spin weight $F_H$, and $\Sigma$ is the positive magnitude of the single-flavor chiral condensate. The first term measures the cost of a spatial twist. The second term selects a preferred orientation. The associated inverse length $\mu_\chi$ obeys
\begin{equation}
 \mu_\chi^2=(m_u+m_d)\Sigma/F_0^2.
\end{equation}
At zero frequency and zero transverse momentum, the Green function along $z$ is proportional to the Fourier transform of $(p_z^2+\mu_\chi^2)^{-1}$. Normalizing the pole contribution at $z=0$ gives $f_\chi(z)=\exp(-\mu_\chi|z|)$. The two-sided squared integral yields
\begin{equation}
 \xi_\chi=\int_{-\infty}^\infty |f_\chi(z)|^2 dz
 =\frac{F_0}{\sqrt{(m_u+m_d)\Sigma}} .
 \label{chi}
\end{equation}
With $g_\pi=F_\pi=1$, this gives $E_\pi=\hc/\xi_\chi$ in physical units and reproduces the leading pion energy. In the infinite-volume chiral limit this length diverges even if the internal charge profile contracts. Projection to one dimension and squaring do not commute. Equation~(\ref{chi}) describes a projected pole and supplies no identity with the three-dimensional integral in Eq.~(\ref{eq:law}). Its normalization follows from the two-sided measure.

\begin{figure}[tb]
\includegraphics[width=\columnwidth]{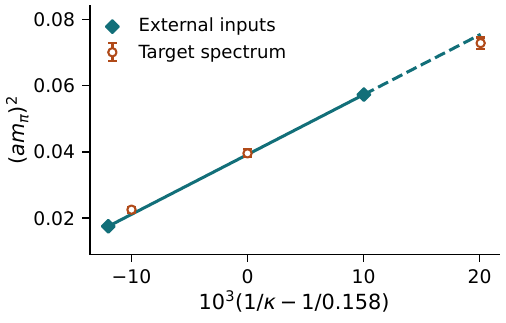}
\caption{Chiral comparison at $\beta=5.6$. Diamonds fix the line using external simulations \cite{chow}. Open circles show the three target masses in squared lattice units, with their quoted mass errors at fixed scale. The solid segment interpolates and the dashed segment extrapolates.}
\label{chiplot}
\end{figure}

\lead{Pion masses from external inputs}
The leading Wilson mass shift can be absorbed in a critical hopping parameter \cite{sharpe,bar}. At fixed bare coupling this motivates $y=(am_\pi)^2\simeq A(1/\kappa-1/\kappa_c)$. We determine the line from the outermost nontarget points on the $32^3\times64$ lattice at $\beta=5.6$ in Table~2 of Chowdhury \textit{et al.} \cite{chow}. The pairs $(\kappa,am_\pi)$ are $(0.15775,0.2394)$ and $(0.15830,0.1322)$. With $x=1/\kappa$,
\begin{equation}
 y(x)=y_1+(y_2-y_1)\frac{x-x_1}{x_2-x_1}.
\end{equation}
These external masses fix the slope and intercept. With $\hc/a=2.56$ GeV we find $703.5$, $506.7$, and $371.7$ MeV against $691$, $509$, and $384$ MeV (Fig.~\ref{chiplot}). Table~\ref{tab:data} reports the lengths and signed errors. The heaviest point requires extrapolation. Replacing the second anchor by $0.15815$ or $0.158125$ raises the mean pion error from $1.82\%$ to $2.45\%$ or $2.71\%$. Standard leading chiral scaling gives these values without finite-volume or cutoff corrections. The spherical and centered pion errors are $42.22\%$ and $53.54\%$.
\begin{figure}[tb]
\includegraphics[width=\columnwidth]{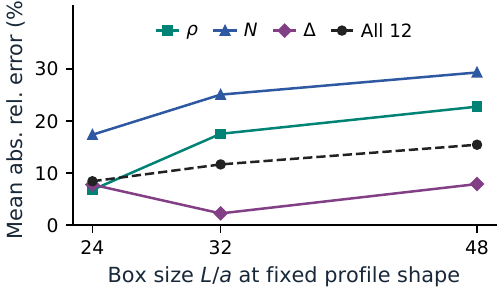}
\caption{Sensitivity to the size of the averaging cell. Only $L/a=24$ matches the input lattice. The other two points per curve use the same fitted shapes in larger cells. The dashed curve includes the three unchanged chiral estimates.}
\label{fig:vol}
\end{figure}

\lead{Volume dependence}
For a fixed localized shape the spatial mean vanishes as $L^{-3}$ for large $L$. Holding the fitted profiles and lattice spacing fixed, we increase $L/a$ from 24 to 32 and 48 (Fig.~\ref{fig:vol}). The combined error rises to $11.67\%$ and $15.44\%$ ($0.079$ and $0.098$ dex). These are sensitivity calculations, not new lattice measurements. The $0.053$ dex result thus applies to the original box. Repeating the measurements on matched ensembles of different volumes would distinguish a physical length from a box-dependent subtraction.

\lead{A decisive test}
For an independent test, specify a common renormalized energy-density covariance for all four channels before measuring the spectrum. The short-distance singularity of two energy densities makes the zero-separation normalization sensitive to contact terms \cite{meyer,zoller}. A common flow prescription \cite{luscher,makino} would permit a resolution study with matched physical smoothing radii and several lattice spacings. A physical length must remain distinguishable from the smoothing scale.

Both the spin weights and the choice to center the profiles were explored on these data. The test is retrospective. For a common coupling, the spatial law predicts $M_N\xi_N=M_\rho\xi_\rho$ and $M_\Delta\xi_\Delta=2M_\rho\xi_\rho$ on new ensembles. It also requires $\xi_\pi$ to grow toward the chiral limit. The charge profiles reproduce the nonpion hierarchy but violate the pion trend. Chiral scaling restores the ordering with two external inputs. A universal explanation of rest mass requires one independently specified correlator to pass both tests.

\lead{Data availability}
The source package includes the published inputs \cite{profiles,delta,chow}, numerical integration, spin checks, and chiral comparison. End Matter describes a separate temporal estimator \cite{suwa} on one public test field \cite{milc}. It contributes no input to the mass predictions.

\lead{Acknowledgments}
Zhicheng He is supported by the National Natural Science Foundation of China (Grant Nos. 12633004, 12192220, 12192221), and the National SKA Program of China (No. 2025SKA0130100).

\section*{End Matter}
\lead{Static response of energy-density fluctuations}
Write the nonlocal energy on a spatial slice as
\begin{equation}
 E_{\rm pair}=\frac12\int d^3x\,d^3y\,
 \mathcal K_{00}(\mathbf x,\mathbf y)|f_{xy}|^2 .
 \label{eq:pairkernel}
\end{equation}
Here $f_{xy}$ is the normalized correlation coefficient. The factor $1/2$ counts distinct pairs once. The local stress is counted separately in the macroscopic theory \cite{heTensor,heDE}. For a homogeneous source, dividing by the total volume removes one spatial integral. A constant $\mathcal K_{00}=\lambda C_0$ then yields the coherence-volume law in the Letter, with the shape factor absorbed into $\xi^3=\int d^3r\,|f|^2$.

To examine a possible microscopic response, let $X=(c\tau,\mathbf r)$, $r=|\mathbf r|$, and $R^2=r^2+c^2\tau^2$. In a four-dimensional Euclidean conformal vacuum, the separated-point correlator is \cite{osborn}
\begin{align}
 G(X)&=\langle\delta T_{00}(X)\delta T_{00}(0)\rangle\nonumber\\
 &=\frac{C_T(\hc)^2}{R^8}
 \left[\left(1-\frac{2c^2\tau^2}{R^2}\right)^2-\frac14\right].
 \label{eq:TTfour}
\end{align}
Here $\delta T_{00}=T_{00}-\langle T_{00}\rangle$ and $C_T$ specifies the stress-tensor normalization of the theory. We define the zero-frequency Euclidean correlator by
\begin{equation}
 \mathcal K_{00}^{\rm stat}(r)=
 \frac{1}{\hbar}\int_{-\infty}^{\infty}d\tau\,G(c\tau,\mathbf r).
\end{equation}
With $u=c\tau/r$, the time integration removes one inverse power of distance. Keeping the tensor projection gives, for $r>0$,
\begin{align}
 \mathcal K_{00}^{\rm stat}(r)
 &=\frac{C_T\hc}{r^7}\int_{-\infty}^{\infty}du
 \left[\frac{3/4}{(1+u^2)^4}-\frac{4u^2}{(1+u^2)^6}\right]\nonumber\\
 &=\frac{C_T\hc}{r^7}
 \left(\frac{15\pi}{64}-\frac{7\pi}{64}\right)
 =\frac{\pi C_T}{8}\frac{\hc}{r^7} .
 \label{eq:seventh}
\end{align}
This kernel has dimensions of energy per volume squared. Identifying it with the amplitude in Eq.~(\ref{eq:pairkernel}) is an additional dynamical hypothesis. The squared weight must be specified independently to avoid counting the same correlations twice.

\lead{Scaling and the short-distance limit}
For a localized state let $W(\mathbf x/\xi,\mathbf y/\xi)$ include the spatial support and $|f_{xy}|^2$. If its shape is fixed and the renormalized integral scales homogeneously, substituting $\mathbf x=\xi\mathbf u$ and $\mathbf y=\xi\mathbf v$ gives
\begin{equation}
 E_{\rm pair}=\frac{\pi C_T}{16}\frac{\hc}{\xi}
 \left[\int d^3u\,d^3v\,
 \frac{W(\mathbf u,\mathbf v)}{|\mathbf u-\mathbf v|^7}\right]_{\rm ren}.
 \label{eq:scaledpair}
\end{equation}
The distinction between a density in a homogeneous medium and the total energy of a localized state accounts for one factor of $\xi^3$. The change in the response kernel accounts for the seven inverse powers of length.

For $f_{xx}=1$ the unrenormalized radial integral diverges as $\int_0 dr\,r^{-5}$. Excluding just the coincident point is insufficient. Contact terms and a subtraction prescription are essential \cite{zoller}. Renormalization can introduce logarithms, and confinement supplies an additional scale in QCD. Neither the finite coefficient nor its sign follows from Eq.~(\ref{eq:seventh}) alone. The spatial test uses Eq.~(\ref{eq:hadronmass}) in all four channels. The combined test replaces only the pion estimate by the externally calibrated chiral relation. Neither test measures the static kernel.

\lead{Uncertainty in the pion profile}
To assess sensitivity to the profile parameters we vary $m_0$ and $\sigma$ independently within the quoted one-error ranges in Table II of Ref.~\cite{profiles}. The corresponding endpoint predictions span $0.517$--$0.553$ and $0.671$--$0.780$ GeV. The ranges remain disjoint and ordered oppositely to the measured energies. These ranges describe sensitivity to the two shape parameters. The joint covariance of the profile shapes and spectra is unavailable, so we assign no goodness-of-fit probability.

\lead{Robustness of the original spherical test}
Reducing the radial limit to $10a$ or $8a$ gives $D=0.120$ or $0.112$ dex, respectively. Summing the fitted functions on a $24^3$ grid, excluding the origin and using one periodic cell, gives $0.132$ dex. Using only the longitudinal or transverse $\rho$ profile gives $0.129$ or $0.127$ dex. The half-box radius defines the spherical baseline. The main nonpion estimates use the entire centered periodic cell. Finite volume, discretization, and the functional form introduce further uncertainties.

\lead{A constraint on the spatial observable}
The pion discrepancy also admits a direct test in position space. For a spherical profile define the running volume
\begin{equation}
 V(R)=4\pi a^3\int_0^R x^2 |f_\pi(x)|^2 dx .
\end{equation}
Positivity makes $V(R)$ nondecreasing. For the heaviest pion the length required by spectroscopy is $0.286$ fm, below the reconstructed $0.369$ fm. Reducing the integration domain can bring this point closer to equality. For the lightest pion the required length is $0.514$ fm, compared with $0.272$ fm from the profile. In this case any reduction of the domain increases the error. The required volume exceeds the measured proxy by a factor of $6.7$.
Extending the fitted spherical profile to infinity gives only $0.276$ fm for the lightest pion. This extrapolation tests the functional form and cannot recover spatial information beyond the lattice. The opposite directions of the two corrections preclude a common change of integration radius as a remedy.

\lead{Propagation length}
For a stable particle at rest we write the spectral identity
\begin{equation}
 E_H=M_Hc^2=\hbar c/\xi_{\tau,H}.
 \label{law}
\end{equation}
Here $\xi_{\tau,H}$ measures the decay of the full channel. In the main text, $\xi_H$ measures the spatial extent of an internal distribution \cite{profiles}. Equation~(\ref{eq:hadronmass}) would require $\xi_H=g_HF_H\xi_{\tau,H}$, reducing to $\xi_H=F_H\xi_{\tau,H}$ in the unit-coupling test.

\lead{Squared temporal coherence}
Let $u=c\tau$ denote Euclidean time expressed as a distance. Consider a zero-momentum correlator at infinite temporal extent with one forward pole of positive energy $E_H$. Normalize its pole contribution to unity at the origin and reflect the forward branch evenly,
\begin{equation}
 f_{\tau,H}(u)=\exp[-E_H|u|/(\hbar c)] .
\end{equation}
The reflection defines a symmetric integration measure even when the physical backward channel has different quantum numbers. The normalization refers to the extrapolated pole amplitude, excluding local contact terms. The squared correlation integral is then
\begin{align}
 \xi_{\tau,H}&=\int_{-\infty}^{\infty}|f_{\tau,H}(u)|^2\,du\nonumber\\
 &=2\int_0^\infty e^{-2E_Hu/(\hbar c)}\,du
 =\frac{\hbar c}{E_H}.\label{square}
\end{align}
The two time directions cancel the factor of two in the squared exponential. No spin weight or difference order enters the identity. Its unit coefficient depends on this choice of measure. Integrating the forward branch alone gives half the length.

\lead{What changes for several energies?}
For $f(u)=\sum_i p_i\exp[-E_i|u|/(\hbar c)]$ with nonnegative weights summing to one and $E_i\ge E_0>0$, squaring the sum retains every interference term,
\begin{equation}
 \xi_\tau=\sum_{i,j}p_i p_j\frac{2\hbar c}{E_i+E_j}
 \le \frac{\hbar c}{E_0}.
\end{equation}
Any weight above the ground state makes the inequality strict. Thus an integral over the full normalized signal generally overestimates the lowest energy when inverted. Isolating the ground state is the numerical challenge.

\lead{A direct measurement}
For a forward exponential at time slice $t$ on an isotropic lattice of spacing $a$, the simplest estimator is
\begin{equation}
 \frac{a}{\xi_\tau}=\log\frac{C(t)}{C(t+1)}.
\end{equation}
For a periodic sum of forward and backward exponentials of equal energy, the corresponding expression is $\operatorname{arcosh}[(C(t-1)+C(t+1))/(2C(t))]$. Both eliminate the amplitude. We use these local estimates as our reference and compare them with a frequency-space extraction. Neither procedure directly integrates the full signal in Eq.~(\ref{square}).

\lead{Numerical cross-check}
Write $e=aE/(\hbar c)$. Generalized moment methods use imaginary-time Fourier components to estimate excitation gaps \cite{suwa}. We use divided differences in the lattice momentum squared. Let $T$ denote the number of time slices. For a real correlator $C(t)$ set
\begin{align}
 \omega_j&=2\pi(j+\delta)/T,\qquad x_j=4\sin^2(\omega_j/2),\\
 D_0(j)&=\sum_{t=0}^{T-1}C(t)\cos(\omega_j t).
\end{align}
The offset $\delta$ is zero for mesons and $1/2$ for baryons. For distinct ascending nodes define
\begin{equation}
 D_k(j)=\frac{D_{k-1}(j)-D_{k-1}(j+1)}{x_{j+k}-x_j}.
\end{equation}
The order-$n$ estimator uses $n+1$ modes,
\begin{align}
 s_n&=D_{n-1}(1)/D_n(0)-x_0,\label{ratio}\\
 \widehat e_n&=2\,\operatorname{arsinh}(\sqrt{s_n}/2),\qquad
 \frac{\widehat\xi_{\tau,n}}{a}=\frac{1}{\widehat e_n}.
\end{align}
The subtraction of $x_0$ matters for antiperiodic propagation. The estimator requires a nonzero denominator and positive $s_n$.

For a pole $Z/(x+s)$, where $s=4\sinh^2(e/2)$, the $k$th difference equals $Z/\prod_{i=j}^{j+k}(x_i+s)$. Equation~(\ref{ratio}) recovers $s$ at any order $n\ge1$ for this pure pole. An additive constant from a forward exponential cancels for $n\ge2$. With several positive residues the estimate becomes a weighted mean of pole positions, with weights $Z_b/\prod_{i=0}^{n}(x_i+s_b)$. Increasing the order suppresses heavier poles but may amplify statistical noise. No particular order follows from Eq.~(\ref{law}).

\begin{table}[t]
\caption{Temporal energy estimates in lattice units. The last column gives $100(\widehat e_6/e_{\rm ref}-1)$. Digits distinguish the estimators and carry no ensemble error interpretation.}
\label{timetab}\begin{ruledtabular}
\begin{tabular}{ccrrr}
$\kappa$&Channel&$e_{\rm ref}$&$\widehat e_6$&Difference (\%)\\
\hline
0.125&$\pi$&0.28291&0.28287&-0.013\\
0.125&$\rho$&0.28290&0.28288&-0.008\\
0.125&$N$&0.42364&0.42468&+0.246\\
0.125&$\Delta$&0.42365&0.42467&+0.242\\
\hline
0.120&$\pi$&0.56431&0.56511&+0.143\\
0.120&$\rho$&0.56419&0.56483&+0.113\\
0.120&$N$&0.84568&0.85211&+0.760\\
0.120&$\Delta$&0.84568&0.85210&+0.758\\
\hline
0.115&$\pi$&0.83169&0.83677&+0.610\\
0.115&$\rho$&0.83136&0.83536&+0.482\\
0.115&$N$&1.24619&1.28171&+2.850\\
0.115&$\Delta$&1.24619&1.28169&+2.848\\

\end{tabular}
\end{ruledtabular}
\end{table}
\begin{figure}[tb]
\includegraphics[width=\columnwidth]{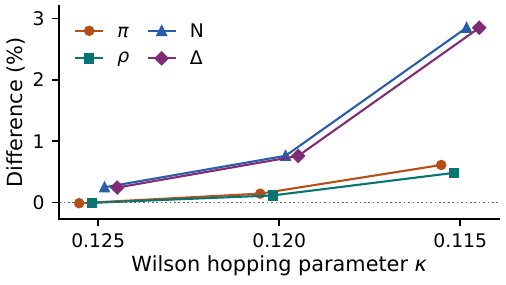}
\caption{Signed differences at sixth order. Horizontal offsets separate the channels. The two baryon estimates track each other closely, with the largest differences at $\kappa=0.115$.}
\label{timefig}\end{figure}

\lead{Numerical test}
We use a single publicly distributed MILC sample field \cite{milc} on $8^3\times32$ sites. This file serves as a numerical test case. We assume neither a physical scale nor a thermalized ensemble. We invert the Wilson operator for degenerate valence quarks at three hopping parameters. Quarks have periodic spatial and antiperiodic temporal boundary conditions. Four point sources at the spatial origin and times $0,8,16,24$ are averaged before transforming. The sources share one gauge field.

The zero-momentum meson contractions use the pseudoscalar and the average over three spatial vector components. The color-antisymmetric $uud$ contractions use projected spin components. In the ordered basis $(\uparrow\uparrow\downarrow,\uparrow\downarrow\uparrow,\downarrow\uparrow\uparrow)$ the nucleon weights are proportional to $(2,-1,-1)$ and the spin-$3/2$ weights to $(1,1,1)$. We average spin projections, including the aligned states for the $\Delta$, and combine forward propagation with the reversed lower components.

We average local effective energies at $t=10,\ldots,14$ using the periodic formula for folded mesons and the forward ratio for baryons. Both estimates may retain excited states and backward propagation. The two procedures use the same measurements.

\lead{Results}
Across the twelve rows of Table~\ref{timetab}, the mean absolute relative differences for orders one through six are $413.32$, $132.90$, $31.93$, $7.13$, $2.03$, and $0.76\%$, respectively. We report the best of these six orders. The estimator has no fitted mass or amplitude, but the choice of order is data dependent. Moving the reference window to $8$--$12$ or $11$--$15$ gives $0.72\%$ or $0.80\%$ at sixth order. These shifts measure window dependence only.

The largest meson difference is $0.61\%$ and the largest baryon difference is $2.85\%$. Figure~\ref{timefig} shows the systematic increase toward the heavier valence masses. The near degeneracy of the two meson channels and separately of the two baryon channels prevents a meaningful test of spin splittings. The twelve comparisons therefore provide much less information than twelve independent spectroscopic measurements.

\lead{Implications for coherence energy}
The pole position already includes the energy of the entire channel. Multiplying $\widehat e_6$ by the proposed spatial weights $(1,3,3,6)$ for $(\pi,\rho,N,\Delta)$ increases the mean absolute difference to $228.10\%$. In a single-pole limit such a multiplication would rescale the exact answer by the weight itself. A separate spin factor therefore has no role in Eq.~(\ref{law}).

\lead{Scope of the comparison}
The mean absolute relative difference of $0.76\%$ characterizes the agreement of two estimators on the same time series. It cannot be assigned to the spatial predictions in the Letter. The combined spatial and chiral estimates give a mean absolute relative error of $8.44\%$ and an rms logarithmic error of $0.053$ dex at $L/a=24$. A prospective test of the frequency estimator would fix the order in advance and evaluate statistical errors on independent gauge ensembles.
 
\end{document}


\title{Supplemental Material for\\Testing the Coherence Energy Hypothesis with Hadron Masses}
\author{Zhicheng He}
\affiliation{Department of Astronomy, University of Science and Technology of China, Hefei, Anhui 230026, China}
\affiliation{School of Astronomy and Space Science, University of Science and Technology of China, Hefei 230026, China}
\author{Shusheng Xu}
\affiliation{School of Science, Nanjing University of Posts and Telecommunications, Nanjing 210023, China}
\maketitle
\raggedbottom
\setlength{\abovedisplayskip}{7pt plus 1pt minus 1pt}
\setlength{\belowdisplayskip}{7pt plus 1pt minus 1pt}
\setlength{\parskip}{3pt}
\section*{I. The hierarchical coherence hypothesis for the origin of mass}
What a proton contributes to a galaxy is its full rest mass. To predict that mass, a microscopic theory must explain the energy of the quark and gluon fields. To compute the baryonic mass of a galaxy, an astronomer can use the measured proton mass without resolving any of those fields. The same energy thus has two descriptions. At one level it is an outcome of internal dynamics. At the next it is part of the mass of a constituent.

We propose that this change of role can recur. Correlations among the fields resolved at a given level may contribute to the energy of a composite. When that composite becomes a constituent of a larger system, its mass carries the contribution forward. The larger system can support correlations of its own. The proposed universality concerns this mechanism for composite mass. The origin of elementary mass parameters remains open. Bracketed references follow the numbering of the Letter.

\heading{A mass relation for successive levels}
Let $P$ be an isolated composite in its rest frame. Denote its constituents by $A\in\mathcal C(P)$ and use $\ell$ to label the physical level. For well-defined constituent rest energies, the proposal in the Letter reads
\begin{equation}
 M_P^{(\ell)}c^2=\sum_{A\in\mathcal C(P)} M_A^{(\ell-1)}c^2
       +E_{\conv,P}^{(\ell)}+E_{\coh,P}^{(\ell)}.
 \label{rec}
\end{equation}
Here $E_{\conv,P}^{(\ell)}$ includes relative kinetic energy and the interaction energies assigned outside the coherence sector. Its sign can be negative. The proposed $E_{\coh,P}^{(\ell)}$ describes correlations at the level of $P$ that the constituent masses do not yet contain. Both terms must refer to the same reference state. For confined quarks a field-theory matching prescription replaces the free-constituent interpretation (Sec.~III).

\heading{Why a lower-level contribution appears exactly once}
Write $D_P=E_{\conv,P}+E_{\coh,P}$ and let $i$ label the constituents of each $A$. Substitution of Eq.~(\ref{rec}) for every $M_A$ gives
\begin{equation}
 M_Pc^2=\sum_A\sum_{i\in\mathcal C(A)}m_i c^2+\sum_A D_A+D_P .
 \label{twostep}
\end{equation}
The term $\sum_A D_A$ is precisely what has already entered $\sum_A M_Ac^2$. For instance, if the input is the mass of a neutral atom, that input includes the internal energies of the nucleons, nuclear binding, and electronic binding. Adding any of these energies again at the galactic level would change the predicted mass without adding a physical interaction.

The physical reason a rest mass can carry this information is the dispersion relation of a stable isolated state. At small momentum $\mathbf p$, $E_A(\mathbf p)=\sqrt{M_A^2c^4+c^2|\mathbf p|^2}=M_Ac^2+|\mathbf p|^2/(2M_A)+\cdots$. Once the rest energy has been matched, the same $M_A$ governs the leading kinetic energy of the composite. Internal dynamics therefore enters the motion of the object even when its internal fields are unresolved.

\heading{What would establish a common origin?}
Equation~(\ref{twostep}) is an accounting identity. A dynamical hypothesis must specify which fluctuations carry energy and how their measured correlations predict it. The squared-correlation prescription in Ref.~[1] supplies a candidate rule. Section~II derives the change of description at a transition between physical levels. Sections~III and IV identify the distinct measurements needed to test the rule.

\clearpage
\section*{II. How interaction energy enters the mass of a new constituent}
Consider a fixed isolated system containing a bound subsystem $A$ and its environment. For clarity, first take $A$ at rest in the system frame and neglect external shifts of its internal energy. In one description, the constituents of $A$ are explicit. In the next, a single degree of freedom with rest mass $M_A$ represents the bound state. This replacement requires that the processes of interest leave its internal state unchanged to the required accuracy. Relative motion, external interactions, and any resolved excitations remain explicit.

\heading{A finite change of level}
Let $\mathcal M_{\coh}^{(\ell)}$ be the mass equivalent of the coherence energy already included in the constituents. Let $U_{\cross}^{(\ell)}$ be the remaining coherence energy carried by correlations between resolved constituents. Use a common rest frame and keep all other energies in $E_{\rm ref}$. If the description changes only the assignment of these energies, then
\begin{equation}
 M_{\phys}c^2=E_{\rm ref}+c^2\mathcal M_{\coh}^{(\ell)}+U_{\cross}^{(\ell)} .
 \label{fixed}
\end{equation}
Denote by $Q_{\ell+1}$ the energy of the correlations that become internal when the composites at level $\ell+1$ replace their constituents. Each such contribution leaves the explicit interaction energy and enters the rest energies once. Hence
\begin{align}
 c^2\big[\mathcal M_{\coh}^{(\ell+1)}-\mathcal M_{\coh}^{(\ell)}\big]
 &=Q_{\ell+1}=U_{\cross}^{(\ell)}-U_{\cross}^{(\ell+1)}.
 \label{step}
\end{align}
For example, when nucleons are used as constituents, the energy assigned to internal QCD correlations is carried by their masses. Correlations between separate baryonic structures in a galactic magnetic field are still explicit. Their amplitude has to be determined at the galactic level. Equation~(\ref{step}) supplies no conversion factor from the energy of QCD fields to magnetic energy.

\heading{Scale notation for distinct physical transitions}
The finite relation applies even when the physical levels are widely separated. To express it as a scale equation, let $L_k$ label the transition to level $k$ and set $t=\ln(L/L_0)$, $t_k=\ln(L_k/L_0)$. For an initial description preceding these transitions, write
\begin{equation}
 c^2\mathcal M_{\coh}(t)=c^2\mathcal M_{\coh,0}+\sum_k Q_k\Theta(t-t_k),
 \qquad U_{\cross}(t)=U_{\cross,0}-\sum_k Q_k\Theta(t-t_k).
 \label{scale}
\end{equation}
Differentiation in the sense of distributions gives
\begin{equation}
 c^2\frac{\dd\mathcal M_{\coh}}{\dd\ln L}
 =-\frac{\dd U_{\cross}}{\dd\ln L}
 =\sum_k Q_k\delta(t-t_k).
 \label{flow}
\end{equation}
Adding the two derivatives in Eq.~(\ref{fixed}) gives
\begin{equation}
 \frac{\dd M_{\phys}}{\dd\ln L}=0 .
 \label{phys}
\end{equation}
The invariant here is the mass of the \emph{same} isolated system. A proton and a galaxy have different physical masses. The label $L$ orders changes of description and need not be varied within any hadron.

\heading{Limits of the transfer law}
If matching also changes the reference energies, Eq.~(\ref{phys}) requires $c^2\,\dd\mathcal M_{\coh}=-\dd U_{\cross}-\dd E_{\rm ref}$. A full renormalization calculation must determine these changes. Actual formation of a bound state can release radiation, so the mass of the material subsystem alone can decrease.

\clearpage
\section*{III. The proton as an observable and as an input to a galaxy}
\heading{The observer inside a proton}
Imagine that an observer can measure the rest energy of a proton and identify its valence content, but has no information about gluon fields or the motion of the quarks. Using the current masses quoted in the Letter [17], the observer would assign only about $9$ MeV to the three quarks. The unaccounted fraction in this inventory would be
\begin{equation}
 f_p(\mu)=\frac{M_p-2m_u(\mu)-m_d(\mu)}{M_p}
 \simeq 1-\frac{9}{938}\simeq 0.990 .
 \label{short}
\end{equation}
The comparison uses the $\overline{\rm MS}$ scheme at $\mu=2$ GeV. The QCD energy-momentum tensor includes both quark and gluon contributions [5,8--10]. Free valence quarks do not provide a physical dissociation threshold. Thus the numerator is scheme dependent and cannot be interpreted as a measured binding energy or a measured fraction of coherence energy.

\heading{Two distinct uses of the hadron formula}
The hierarchy asks which terms contribute to the rest energy. The stronger spatial hypothesis of Eq.~(5a) of the Letter predicts the entire rest energy. For the proton the two descriptions can be written together as
\begin{align}
 M_pc^2 &= [2m_u(\mu)+m_d(\mu)]c^2+E_{\conv,p}(\mu)+E_{\coh,p}(\mu),\label{proton}\\
 M_H^{\rm pred}c^2 &= g_H\left[\frac{n^2}{4}+J(J+1)\right]\frac{\hc}{\xi_H},
 \qquad M_p^{\rm pred}c^2=3g_p\frac{\hc}{\xi_p}.
 \label{spin}
\end{align}
The final factor follows from $n=3$ and $J=1/2$. If the prediction is successful, it can replace the left side of Eq.~(\ref{proton}) to the accuracy of the model. Adding it to the right side would count the full proton energy twice. Isolating $E_{\coh,p}$ further requires an independent definition of $E_{\conv,p}$ in the same scheme.

\heading{The observer in a galaxy}
Now take the measured baryonic mass $M_b$ within a specified aperture. It already includes the proton contribution just discussed. A proposed correspondence for the equivalent gravitating mass in the same aperture is
\begin{equation}
 M_{\rm dyn} \ \stackrel{?}{=}\ M_b+
 \frac{E_{\conv,g}+E_{\coh,g}}{c^2},\qquad
 f_g=\frac{M_{\rm dyn}-M_b}{M_{\rm dyn}} .
 \label{gal}
\end{equation}
For illustration, $M_{\rm dyn}=4\times10^{11}M_\odot$ and $M_b=7\times10^{10}M_\odot$ give $f_g=0.825$. The excess relative to the counted constituents is $f/(1-f)$, about $103$ for the proton and $4.7$ for this galaxy. The analogy lies in what each observer leaves unresolved. The two ratios need not agree. Galactic dynamics measures a gravitational response that depends on geometry and the assumed force law.

\heading{Can ordinary baryonic binding supply the excess?}
For an isolated virialized baryonic model, $2K+W_{bb}=0$ with $W_{bb}=-GM_b^2/R_g$. The ordinary correction is
\begin{equation}
 \Delta M_{\rm bind}=\frac{K+W_{bb}}{c^2}=-\frac{GM_b^2}{2R_gc^2}.
 \label{bind}
\end{equation}
With $R_g=10$ kpc the correction is $-1.17\times10^4M_\odot$, only $3.6\times10^{-8}$ of the illustrative excess in magnitude. The estimate isolates baryonic self-gravity. Other sources of the galactic potential would also enter the full virial balance.

\clearpage
\section*{IV. What could be universal across the three physical levels?}
The proton and the galaxy illustrate the inheritance of mass. A cosmic scalar field poses a different question. Could correlations also contribute to a smooth energy density and pressure? The proposal has two parts. The first describes how composite masses enter the next physical level. The second postulates a common dependence of energy on correlations, even for a field that has no decomposition into isolated bound objects.

\heading{A common candidate for the energy}
For a field observable $X_\ell$ at level $\ell$, define $\delta X_\ell=X_\ell-\langle X_\ell\rangle$ and $\sigma_\ell^2(\mathbf x)=\langle(\delta X_\ell(\mathbf x))^2\rangle$. For real fluctuations of finite, nonzero variance, the proposed equal-time prescription [1] is
\begin{align}
 r_\ell(\mathbf x,\mathbf y)&=
 \frac{\langle\delta X_\ell(\mathbf x)\,\delta X_\ell(\mathbf y)\rangle}
 {\sigma_\ell(\mathbf x)\sigma_\ell(\mathbf y)},\nonumber\\
 E_{\coh}^{(\ell)}&=\frac12\int \dd^3x\,\dd^3y\,
 \mathcal K_\ell(\mathbf x,\mathbf y)\,|r_\ell(\mathbf x,\mathbf y)|^2 .
 \label{rule}
\end{align}
The symmetric kernel has dimensions of energy per squared volume. It specifies the response to the correlations. The factor $1/2$ counts each distinct pair once. Local terms and contributions already absorbed into the masses of constituents must be excluded by matching. For a quantum field this also requires a choice of operator and a prescription for short-distance singularities.

\heading{Which quantities change from one level to the next?}
For a hadron, the End Matter discusses a candidate response proportional to $\hc/|\mathbf x-\mathbf y|^7$ at separated points. If one length $\xi_H$ sets both spatial integrals and the renormalized response retains this scaling, the powers combine as $\xi_H^{6}\xi_H^{-7}=\xi_H^{-1}$. This motivates the length dependence in Eq.~(\ref{spin}). Establishing the connection to the measured charge profiles requires additional QCD input.

In a galaxy, the proposed carriers are magnetic fluctuations associated with distinct baryonic structures [2]. A direct test would use a magnetic correlation map to predict the radial acceleration remaining after subtraction of the baryonic prediction. The response normalization and the conversion to a gravitational source must be fixed independently of the rotation curve being tested.

\heading{Ultralight scalar fluctuations and dark energy}
For a statistically homogeneous scalar field with variance $C_0$, suppose $\mathcal K_\phi=\lambda_\phi C_0$ over the correlated region [3]. Translational invariance removes one volume integral. In the large-volume limit,
\begin{equation}
 \rho_{\coh,\phi}=\frac{E_{\coh,\phi}}{V}
 =\frac{\lambda_\phi C_0}{2}\int\dd^3r\,|r_\phi(\mathbf r)|^2
 =\frac{\lambda_\phi C_0}{2}\xi_\phi^3 .
 \label{scalar}
\end{equation}
This energy density alone does not imply accelerated expansion. For a separately conserved homogeneous scalar sector with total energy density $\rho_X$ and pressure $P_X$, a comoving volume $V\propto a^3$ obeys
\begin{equation}
 \dd(\rho_X V)=-P_X\,\dd V,\qquad
 P_X=-\rho_X-\frac13\frac{\dd\rho_X}{\dd\ln a}.
 \label{cosmo}
\end{equation}
Here $a$ is the cosmic scale factor. The expansion changes the physical state, so Eq.~(\ref{phys}) does not describe this evolution. Scalar coherence would contribute to acceleration for $\rho_X+3P_X<0$. Its cosmological origin must be tested through the expansion and perturbations. Neither a proton mass nor a galactic mass excess fixes the scalar response.

\heading{A test of universality}
The strongest evidence would be a common derivation of the response in Eq.~(\ref{rule}) that predicts the normalizations for the different fields. If each normalization is chosen to reproduce the energy it is meant to explain, the same squared correlation can describe unrelated phenomena. Independent predictions of the spectrum, acceleration profile, and cosmic pressure distinguish these possibilities.